\documentclass[10pt,letterpaper,twocolumn]{article}
\usepackage[letterpaper,hmargin=.62in,vmargin=.66in,headheight=13pt,headsep=12pt,footskip=22pt]{geometry}
\usepackage[T1]{fontenc}
\usepackage[utf8]{inputenc}
\usepackage{lmodern,amsmath,amssymb,microtype}

\usepackage{graphicx,booktabs,titlesec,fancyhdr,tikz}
\usepackage[font=small,labelfont=bf,labelsep=period]{caption}
\usepackage[numbers,sort&compress]{natbib}
\usepackage{xcolor}
\definecolor{vividviolet}{rgb}{0.62, 0.0, 1.0}
\definecolor{amaranth}{rgb}{0.9, 0.17, 0.31}
\definecolor{palatinateblue}{rgb}{0.15, 0.23, 0.89}
\definecolor{brightpink}{rgb}{1.0, 0.0, 0.5}
\usepackage{hyperref}
\hypersetup{linktoc=all,
  colorlinks, linkcolor={palatinateblue},
  citecolor={brightpink}, urlcolor={amaranth},
  pdftitle={What Does Thermodynamic Geometry Know About the Kerr Horizon?},
  pdfauthor={Yen Chin Ong}}

\renewcommand{\thesection}{\Roman{section}}
\renewcommand{\thesubsection}{\Alph{subsection}}

\titleformat{\section}{\centering\normalsize\bfseries}{\thesection.}{.65em}{\MakeUppercase}
\titleformat{\subsection}{\centering\normalsize\bfseries}{\thesubsection.}{.55em}{}
\titlespacing*{\section}{0pt}{12pt plus 2pt minus 2pt}{7pt}
\titlespacing*{\subsection}{0pt}{9pt plus 2pt minus 2pt}{5pt}
\newcommand{\dd}{\mathrm{d}}
\newcommand{\R}{\mathcal R_{\!R}}
\newcommand{\K}{K_{\rm p}}
\newcommand{\Om}{\Omega_{\rm H}}
\newcommand{\AH}{A_{\rm H}}
\newcommand{\IRS}{T_{\rm IRS}}
\newcommand{\Ds}{\mathcal D}

\newcommand{\ep}{\epsilon}

\allowdisplaybreaks[1]

\begin{document}
\twocolumn[{\centering
{\Large\bfseries What Does Thermodynamic Geometry Know About the Kerr Horizon?\par}
\vspace{9pt}
{\large Yen Chin Ong\par}
\vspace{4pt}
{\small\itshape Center for the Cross-disciplinary Research of Space Science and Quantum-technologies (CROSS-Q),\\
College of Physics, Nanjing University of Aeronautics and Astronautics,\\
29 Jiangjun Road, Nanjing City, Jiangsu Province 211106, China\par}
{\small\href{mailto:ongyenchin@nuaa.edu.cn}{\texttt{ongyenchin@nuaa.edu.cn}}\par}
\vspace{10pt}
\begin{minipage}{0.92\textwidth}\small
The sign of the Ruppeiner scalar curvature has often been invoked to infer the nature of the interactions among the putative microscopic constituents of black holes. For asymptotically flat Kerr black holes, however, the Lorentzian signature of the Ruppeiner metric calls into question the statistical interpretation underlying this hypothesis. Can thermodynamic geometry nevertheless tell us something about a black hole without our knowing what it is made of? Curiously, while the Gaussian curvature at the poles of the Kerr horizon changes sign as the black hole spins up, the Ruppeiner scalar retains the same sign throughout the nonextremal family. This might suggest that there is no simple relationship between the two curvatures. This is, however, not the case. We show that the entropy derivative of the Ruppeiner scalar at fixed horizon angular velocity determines the minimum Gaussian curvature of the horizon, attained at the poles. At fixed nonzero angular velocity, the Ruppeiner scalar attains its unique maximum at Smarr's threshold for a global isometric embedding of the horizon in Euclidean three-space as a surface of revolution. Each value below the maximum belongs to two black holes, only one of which admits this embedding. The two solutions exchange the fractional contributions to the Smarr formula, and the relative errors of the inverse-radius estimate of their Hawking temperatures are reciprocals. We interpret the embedding obstruction using the Gauss map and the Gauss–Bonnet theorem. When the Euclidean embedding fails, the temperature error fixes the ratio of the largest admissible curvature radius of the hyperbolic embedding space to the horizon area radius. Thus Ruppeiner geometry knows about the black hole horizon, regardless of whether there exists an interaction interpretation for its scalar curvature.
\end{minipage}\par\vspace{14pt}
}]
\thispagestyle{empty}
\setlength{\abovedisplayskip}{4.5pt plus 2pt minus 2pt}
\setlength{\belowdisplayskip}{4.5pt plus 2pt minus 2pt}
\setlength{\abovedisplayshortskip}{2pt}
\setlength{\belowdisplayshortskip}{4pt}

\section{Introduction: What Good Is Thermodynamic Geometry?}\label{intro}

\begin{quote}
\itshape
``An open question is whether this geometric
division has physical consequences.''

\hfill --- Larry Smarr (1973) \cite[p.~294]{SmarrSurface}
\end{quote}

In his seminal investigation of the intrinsic geometry of rotating black hole horizons, Smarr discovered that the Kerr family admits a curious geometrical division (hereinafter, the ``Smarr's threshold''). For $|a|/(GM)>\sqrt{3}/2$, the Gaussian curvature of the horizon becomes negative in the vicinity of the poles, precluding a global isometric embedding of the horizon as a surface of revolution in Euclidean three-space. In the concluding section of his paper, Smarr raised the question quoted above. He then went on to ask whether the transition might signal an instability or a bifurcation of the Kerr solution \cite[p.~294]{SmarrSurface}.

More than half a century after Smarr posed his question, we would like to revisit it from the perspective of black hole thermodynamics. In particular, can one tell, from thermodynamic considerations alone, whether the Kerr horizon admits this embedding?

There are two quite different geometries associated with a Kerr black hole \cite{Kerr,ONeill}. Firstly, a spatial section of the event horizon is a two-sphere equipped with a Riemannian metric. Its intrinsic geometry varies with the mass $M$ and angular momentum $J$. Secondly, the space of these parameters is itself two-dimensional. In units in which $\hbar=c=k_{\rm B}=1$, the entropy $S=\AH/(4G)$ endows it with the Ruppeiner metric \cite{RMP,gr-qc/0304015,0802.1326}
\begin{equation}
 g^{\rm R}_{ij}=-\frac{\partial^2 S}{\partial X^i\partial X^j},
 \qquad (X^1,X^2)=(M,J).
 \label{hess}
\end{equation}
Two nearby points on the first surface lie on the \emph{same} black hole, but two nearby points on the second represent \emph{different} black holes. Prima facie there is no reason for the curvature of one surface to tell us anything about the other. 

Perhaps this is why much of the interest in the scalar curvature $\R$ of Eq.~\eqref{hess} has arisen from a different question. In ordinary thermodynamic systems the sign of the curvature has been associated with effectively attractive or repulsive interactions \cite{1007.2160}. Ruppeiner was careful to present the extension to the unknown microscopic degrees of freedom of black holes as a conjecture \cite{1210.2011}. This interpretation has motivated investigations of black hole
microstructures in myriad settings
\cite{1209.1707,1502.00386,1906.10840,2001.10510,2106.06704,2107.14523,2304.06187}.
Thermodynamic geometry has also been widely used to study
black hole phase transitions
\cite{1002.2538,1005.4832,1008.4482}. See \cite{wl} for a recent review. The difficulty is to say what independent physical prediction follows, for example, from describing the microstructure of a black hole as ``Fermi-like'' on the basis of a curvature sign. After all, even for an ordinary gas, a hard-sphere interaction is compatible with vanishing thermodynamic curvature at fixed particle number \cite{2409.19264}.

Another difficulty arises for Kerr spacetimes \cite{1507.06097,2108.13435}. In the Gaussian approximation to fluctuation theory, positive definiteness of the metric ensures that the weight $\exp(-g^{\rm R}_{ij}\delta X^i\delta X^j/2)$ decreases in every direction away from equilibrium\footnote{The Ruppeiner approach was devised in the context of thermodynamic fluctuation theory, in which the probability distribution for the fluctuations is, with thermodynamic parameters $X = \left\{x^i\right\}$,
\begin{equation}
P(x)=Ce^{S(X)} \approx C\exp\left[S(X_0)+\frac{1}{2}{\frac{\partial^2 S}{\partial x^i\partial x^j}}\bigg\rvert_{X_0}\delta x^i\delta x^j\right],
\end{equation}
where $S$ here denotes the total entropy of the system and its reservoir, and $X_0$ is the equilibrium state at which this entropy is maximal subject to the conservation laws. In the limit of an infinite reservoir, only the system contributes to the Hessian. That is,
\begin{equation}
P(x) \propto \exp\left[-\frac{1}{2} g^R_{ij}\delta x^i\delta x^j\right],
\end{equation}
up to a prefactor, so the Ruppeiner metric is directly related to thermal fluctuations.}. 
This interpretation, however, runs into problems for black holes. 
First of all, the assumption that the Ruppeiner metric describes a fluctuation around some equilibrium state
 $X_0$ is already quite problematic, since an isolated, nonextremal, asymptotically flat black hole loses energy through Hawking radiation. But more crucially, the Ruppeiner metric for a Kerr black hole in Eq.~\eqref{hess} has, just like its spacetime geometry, a Lorentzian signature. The Gaussian weight therefore grows along timelike directions and cannot be normalized on the full tangent space of fluctuations in $(M,J)$.

Indeed, this difficulty was already explicitly recognized by {\AA}man, Bengtsson and Pidokrajt more than a decade ago. Upon noting the loss of positive definiteness of the Ruppeiner metric in the black hole context, they cautioned, ``\emph{Many of the preceding arguments have to be rethought in this new context.}'' \cite[Sec.~5]{1507.06097}

As explained in \cite{1507.06097}, the role of the Ruppeiner scalar curvature can be seen from the small geodesic ball expansion in Riemannian geometry
\begin{equation}
\frac{V}{V_0} = 1-\frac{r^2 \mathcal{R}_R(0)}{6 (d+2)} + O(r^4),
\end{equation}
which compares the volume of a small ball $V$ in the thermodynamic manifold of dimension $d$ defined by the Ruppeiner metric with the volume of a ball in flat space, $V_0$, of the same dimension and radius $r$. 
Here $\mathcal{R}_R(0)$ is the Ruppeiner scalar at the center of the ball. Throughout this work we use the convention in which a round sphere has positive scalar curvature, opposite to that of Refs.~\cite{0802.1326,2304.06187}.
Thus we see that the scalar curvature determines the leading correction to the volume of a small ball in the thermodynamic state space. Thus, $\mathcal{R}_R(0)>0$ leads to a smaller volume than in flat space for sufficiently small $r$. Conversely, $\mathcal{R}_R(0)<0$ leads to a larger volume. Should we then expect a smaller fluctuation when $\mathcal{R}_R(0)>0$? The volume comparison alone does not tell us this. In the Gaussian approximation the covariance of the fluctuations is given by the inverse metric at $X_0$. As pointed out in \cite{J1}, in the grand canonical ensemble, particle-number fluctuations in an ideal Fermi gas are smaller than in a classical ideal gas at the same mean particle number, owing to the negative spatial correlations associated with Fermi statistics. In this example, with our sign convention, $\R<0$ is Fermi-like, whereas $\R>0$ is Bose-like, with larger fluctuations \cite{2103.00935}.

For a Lorentzian Ruppeiner geometry, however, ne should consider causal diamonds in place of geodesic balls \cite{1507.06097}, consequently the interpretation would be quite different and still somewhat unclear. What would that mean for any purported ``spacetime atoms'' or ``microstructures'' on the horizon? Unfortunately this crucial question has not received enough attention. Dougherty and Callender \cite{DC} have argued that the analogy between the laws of black hole mechanics and those of thermodynamics is ``not nearly as good as is commonly supposed''. If the analogy itself is in doubt, despite its usefulness, pushing ahead with the interaction hypothesis in the black hole context runs the risk of taking it too far.

Even in differential geometry, what one can infer from a curvature bound depends on the signature. Consider the Bonnet--Myers theorem \cite{Myers}. A uniform positive lower bound on the Ricci curvature of a complete connected Riemannian manifold implies compactness. A corresponding bound on unit timelike vectors in a globally hyperbolic spacetime bounds the timelike diameter \cite[Theorem~1.5]{2401.17017}. In two dimensions $\mathrm{Ric}(v,v)=\tfrac12 R\,g(v,v)$, so the two bounds even require opposite signs of $R$ for the convention $g(v,v)=-1$ on unit timelike vectors. 
Some theorems in Riemannian geometry, such as the Hopf-Rinow theorem, have no direct Lorentzian analog. These examples illustrate the care needed in transferring an interpretation between geometries of different signatures.

Nevertheless, one need not know what a gas is made of to put an upper bound on the efficiency of a heat engine. Can thermodynamic geometry likewise tell us something
about a black hole before we know what a black hole is made of? In this work, we show that the Ruppeiner geometry \emph{does} know whether the Kerr horizon admits the isometric embedding considered by Smarr, and there is a surprisingly simple relationship between the Ruppeiner scalar curvature and the Gaussian curvature of the horizon.

We confine our attention to Kerr black holes for a simple reason. The Schwarzschild family has a 1-dimensional thermodynamic state space, which is intrinsically flat, while its event horizons are round 2-spheres. The introduction of angular momentum renders both the thermodynamic curvature and the embedding problem nontrivial, all within the framework of 4-dimensional asymptotically flat vacuum general
relativity. It is natural to understand this case first before introducing electric charge or additional fields (or changing the asymptotic structure) in future works.

This work is organized as follows. Section~\ref{geometry} relates the variation of the Ruppeiner scalar curvature $\R$ at fixed horizon angular velocity to Smarr's embedding threshold. Section~\ref{balance} connects this result to the inverse-radius estimate of the Hawking temperature \cite{2407.21114}. In Section~\ref{ambient} we ask why Euclidean space should be special and derive a thermodynamic criterion for embedding the horizon in hyperbolic space. We conclude with some discussions in Sec.~\ref{discussion}.

\section{Two curvatures and an embedding}\label{geometry}
\subsection{What happens at the poles of the horizon?}

We first revisit Smarr's embedding argument \cite{SmarrSurface}. One interesting question is: why can a condition on the \emph{whole} horizon be decided at a pole?

Recall the angular momentum parameter $a=J/M$ and the horizon expression $r_+=GM+\sqrt{G^2M^2-a^2}$. It is useful to measure the horizon area in units of $4\pi$ and to use the horizon angular velocity $\omega\equiv \Om$ as the second coordinate. We write
\begin{align}
 u&\equiv\frac{\AH}{4\pi}=r_+^2+a^2=2GMr_+,\qquad
 \omega=\frac{a}{u},\label{area}\\
 z&\equiv u\omega^2=\frac{a^2}{u},\qquad
 \chi\equiv \frac{|a|}{GM}=2\sqrt{z(1-z)},\label{spin}
\end{align}
where $0\leqslant z<1/2$ for nonextremal horizons. In Smarr's notation the scale parameter is $\eta=\sqrt u$ and the squared distortion parameter is $\beta^2=z$ \cite{SmarrSurface}. Note that at fixed $\omega\ne0$, a change in area changes the dimensionless spin, but a change in area at fixed $\chi$ simply rescales the horizon.

In terms of $x=\cos\theta$, the intrinsic horizon metric takes the form \cite{SmarrSurface,math-ph/0509067}
\begin{equation}
 \dd\ell_{\rm H}^2=u\left(\frac{\dd x^2}{f}
 +f\,\dd\phi^2\right),\qquad
 f(x;z)=\frac{1-x^2}{1-z(1-x^2)}.
 \label{horizon}
\end{equation}
For a given stationary black hole, $z$ is a constant parameter. We shall therefore suppress the dependence on $z$ and write $f(x)$, with primes denoting derivatives with respect to $x$ at fixed $z$. 

Intuitively we tend to think that the equator should ``bulge out'' as the black hole spins up. However, at fixed $M$, Eqs.~\eqref{area} and \eqref{horizon} give the equatorial circumference as
\begin{equation}
 C_{\rm eq}=2\pi\sqrt{u f(x=0)}=\frac{2\pi u}{r_+}=4\pi GM,
 \label{equator}
\end{equation}
which is independent of the rotational parameter $a$.
That is to say, the equatorial circumference retains its Schwarzschild value all the way to extremality. The horizon does become more oblate because the meridian shortens. Indeed, the meridian arclength is $\dd\ell=\sqrt{u-a^2\sin^2\theta}\,\dd\theta$ and $u=2GMr_+$ decreases as $|a|$ increases. The ratio of the equatorial to the polar circumference is a measure of the oblateness of the horizon. This quantity, referred to as the ``sphericity''\footnote{Thus the ``sphericity'' of a Kerr black hole is smallest when it is spherical!} by Delgado, Herdeiro and Radu \cite{1804.04910}, was used by these authors to characterize the onset of non-embeddability in Euclidean three-space for both Kerr black holes and rotating black holes with synchronized scalar hair.

The Gaussian curvature of Eq.~\eqref{horizon} is
\begin{equation}
 K(x)=-\frac{f''(x)}{2u}=
 \frac{1-z-3zx^2}{u(1-z+zx^2)^3}.
 \label{gauss}
\end{equation}
The first points to develop negative curvature as the spin increases are the poles, where, with $\K \equiv K(x=1)$, one has
\begin{equation}
 u\K=1-4z=2\sqrt{1-\chi^2}-1.\label{pole}
\end{equation}
Thus $\K$ changes sign when $z$ passes through $1/4$.

Now suppose we try to realize Eq.~\eqref{horizon} as a surface of revolution in Euclidean three-space. Throughout this paper, ``embedding'' means a global isometric embedding as a surface of revolution, in Euclidean three-space unless otherwise specified\footnote{The choice of ambient space is important.
Frolov constructed an embedding in Euclidean four-space
\cite{gr-qc/0601104}, while Gibbons, Herdeiro and Rebelo
obtained a global embedding in hyperbolic three-space
\cite{0906.2768}. This issue also has physical relevance
in the context of quasi-local energy. The Brown--York
prescription calls for a reference embedding in Euclidean
three-space, whereas the Wang--Yau construction allows
one in Minkowski spacetime. The implications of this
difference for surfaces of constant Boyer--Lindquist
radius in Kerr were investigated by Miller, Ray, Wang
and Yau \cite{1708.07532}.}.
As Miller, Ray, Wang and Yau emphasize \cite{1708.07532}, an intrinsic axial symmetry need not be realized by rotations of the ambient space. They also emphasize that negative Gaussian curvature alone does not rule out a general isometric embedding in $\mathbb R^3$.

The radius of each parallel (circle of constant latitude) is $\rho=\sqrt{uf}$. Let us measure the meridional arclength $\ell$ from the north pole. Since $x$ decreases as $\ell$ increases, $\dd x/\dd\ell=-\sqrt{f/u}$, whence $\dd\rho/\dd\ell=-f'(x)/2$. If $H$ is the height of the meridian, Pythagoras' theorem gives
\begin{equation}
 \left(\frac{\dd H}{\dd\ell}\right)^2
 =1-\left(\frac{\dd\rho}{\dd\ell}\right)^2
 =1-\frac{f'(x)^2}{4}.\label{embed}
\end{equation}
The nonnegativity of the left-hand side therefore requires $|f'|\leqslant 2$.
A direct calculation shows that the poles \emph{already saturate the bound} at every spin, whereas $f'(0)=0$ at the equator. For $z\leqslant 1/4$, $f$ is concave throughout, so $|f'|\leqslant 2$ and integrating Eq.~\eqref{embed} gives the global profile. For $z>1/4$, however, writing $|x|=1-\delta$ near either pole gives the series expansion
\begin{equation*}
|f'(x)|=2+2(4z-1)\delta+O(\delta^2).
\end{equation*}
For $z>1/4$, the right-hand side of Eq.~\eqref{embed} is therefore negative arbitrarily close to either pole. Geometrically speaking, the circumference grows faster than is possible for a Euclidean surface of revolution.

To see why the obstruction first arises at the poles, we can consider the Gauss map of the putative surface of revolution. Let $\alpha$ be the angle between its outward unit normal and the positive rotation axis. In a meridional plane, rotating the unit tangent to the curve through a right angle gives the normal. Its vertical component is therefore
\begin{equation}
 \cos\alpha=\frac{\dd\rho}{\dd\ell}=-\frac{f'(x)}{2}.
\end{equation}
For this profile the Gauss map $\mathbf N$ preserves the azimuth $\phi$ and takes $x$ to $\cos\alpha$.
Its Jacobian, the Gaussian curvature, is the signed area ratio of corresponding area elements on the unit sphere and the horizon. More precisely, the oriented area forms satisfy
$\mathbf N^*(\dd A_{\mathbb S^2})=K\,\dd A_{\rm H}$,
so that
\begin{equation}
 K(x)=\frac{\dd\phi\wedge\dd(\cos\alpha)}
 {u\,\dd\phi\wedge\dd x}
 =\frac{1}{u}\frac{\dd\cos\alpha}{\dd x}
 =-\frac{f''(x)}{2u},
\end{equation}in agreement with Eq.~\eqref{gauss}. At the north pole the normal already points due north. For $x=1-\delta$ close to that pole, we have
\begin{equation}
\cos\alpha
=1+(4z-1)\delta+O(\delta^2).
\end{equation}
For $z>1/4$ and sufficiently small $\delta>0$, this exceeds unity.  One could, of course, stop here and conclude by \emph{reductio ad absurdum} that no such Gauss map can exist.

It is instructive, however, to go a little further and ask what precisely this absurdity amounts to geometrically. Recall
that the Gauss map takes values on the unit sphere, whose Cartesian coordinates are
\begin{equation}
 \mathbf N=(\sin\alpha\cos\phi,\,
 \sin\alpha\sin\phi,\,\cos\alpha).
\end{equation}
Thus $\cos\alpha$ is simply the height above the equatorial plane of the unit sphere. At the north pole of the horizon, its image under the Gauss map is already at the greatest possible height, namely unity. Yet, for $\K<0$, moving away from the pole of the horizon would require this height to \emph{increase}. In other words, the putative Gauss map would have to take us \emph{further north than the north pole} of the unit sphere.

The same argument admits an intrinsic formulation. The northern cap $\mathcal C$ bounded by a parallel at distance $\ell$ from the pole has metric
\begin{equation}
\mathrm d\ell_{\rm H}^2
=\mathrm d\ell^2+\rho(\ell)^2\,\mathrm d\phi^2.
\end{equation}
The boundary has unit tangent 
$\mathbf T=\rho^{-1}\partial_\phi$,
with 
\begin{equation}
\nabla_{\mathbf T}\mathbf T
=-\frac{1}{\rho}\frac{\mathrm d\rho}{\mathrm d\ell}
\partial_\ell.
\end{equation}
With inward unit conormal vector $\mathbf n=-\partial_\ell$, the geodesic curvature is
\begin{equation}
k_g=\langle\nabla_{\mathbf T}\mathbf T,\mathbf n\rangle
=\frac{1}{\rho}\frac{\mathrm d\rho}{\mathrm d\ell}.
\end{equation}

The Gauss--Bonnet theorem
\begin{equation}
\int_{\mathcal C}K\,\mathrm dA
+\oint_{\partial\mathcal C} k_g\,\mathrm ds
=2\pi\chi(\mathcal C),
\end{equation}
with $\chi(\mathcal C)=1$ and boundary circumference $C(\ell)=2\pi\rho(\ell)$ gives
\begin{equation}
 \int_{\mathcal C} K\,\dd A
 =2\pi\left(1-\frac{\dd\rho}{\dd\ell}\right)
=2\pi - \frac{\dd C}{\dd \ell}.\label{capGB}
\end{equation}
Thus the integral measures the deficit in the rate of growth of $C$ relative to its Euclidean value $2\pi$. This identity is intrinsic and holds even when the embedding fails. If $\K<0$, every sufficiently small cap about the north pole has negative \emph{curvatura integra}\footnote{We adopt Gauss's original terminology
in honour of the bicentenary of his presentation of the \emph{Disquisitiones Generales circa Superficies Curvas} to the Royal Society of
G\"ottingen on 8 October 1827.}. Hence $\dd\rho/\dd\ell>1$, in violation of Eq.~\eqref{embed}.

Smarr applied Gauss--Bonnet to the entire horizon \cite{SmarrSurface}, for which $\int_{\mathcal H}K\,\dd A=4\pi$ at every value of the spin. Now consider a circle of latitude $\theta=\theta_0$
which divides the horizon into two complementary polar caps. For the southern cap $\mathcal C^{\rm S}$, the orientation of the common boundary is reversed, so that the geodesic curvature term changes sign. That is, for the southern cap,
\begin{equation}
 \int_{\mathcal C^{\rm S}} K\,\dd A
 = 2\pi+\frac{\dd C}{\dd\ell}.\label{southGB}
\end{equation}
Both integrals are nonnegative at every latitude if and only if $|\dd C/\dd\ell|\leqslant 2\pi$.
Now, since $C=2\pi\rho$, Eq.~\eqref{embed} can be rewritten as
\begin{equation}
 \left(\frac{\dd H}{\dd\ell}\right)^2
 =1-\frac{1}{4\pi^2}
 \left(\frac{\dd C}{\dd\ell}\right)^2.
\end{equation}
Thus the nonnegativity of the integrated Gaussian
curvature of every polar cap is precisely the
condition for the meridional profile to exist. 
This is Engman's criterion for a $C^1$ isometric embedding of an axisymmetric two-sphere as a surface of revolution \cite[Theorem~3 and Corollary~5]{math/0201172}. It is the integral over \emph{every} disk centred at \emph{either} pole that matters.

Interestingly, one can also formulate Engman's criterion by considering caps centered at only \emph{one} of the two poles. Indeed, since the integrated Gaussian curvatures of any two
complementary caps must add up to $4\pi$ by the Gauss--Bonnet theorem, the condition for embeddability is equivalently
\begin{equation}
 0\leqslant\int_{\mathcal C}K\,\dd A
 \leqslant 4\pi
\end{equation}
for every cap $\mathcal C$ centered at the north pole, say\footnote{To appreciate the geometrical significance
of the upper bound, observe that
\[
 \left(\frac{\dd H}{\dd\ell}\right)^2
 =\frac{1}{4\pi^2}
 \left(\int_{\mathcal C}K\,\dd A\right)
 \left(\int_{\mathcal C^{\rm S}}K\,\dd A\right).
\]
Embeddability is lost when this equation no longer admits a real solution for $\dd H/\dd\ell$. Suppose, for example, that one of the integrals becomes negative. For the right-hand side to remain nonnegative, the other integral must then also be nonpositive. This, however, contradicts the aforementioned fact that the integrated Gaussian curvatures of two complementary caps must add up to $4\pi$.}. Thus, perhaps somewhat counterintuitively, too much positive integrated curvature is just as much an obstruction to embeddability as negative integrated curvature. In particular, no polar cap of an embeddable horizon can possess more \emph{curvatura integra} than the entire horizon!

Why, then, does computing the Gaussian curvature at the poles suffice for Kerr? In general, even if the Gaussian curvature is positive at both poles, it could become sufficiently negative
at intermediate latitudes for a sufficiently large polar cap to have negative integrated curvature. In fact, Engman's criterion is a global condition involving infinitely many inequalities, one for every polar cap.

The Kerr horizon, however, enjoys a special property. Differentiating Eq.~\eqref{gauss}, we obtain
\begin{equation}
 uK'(x)=-\frac{12zx(1-z-zx^2)}
 {(1-z+zx^2)^4}.
\end{equation}
Since $1-z-zx^2\geqslant 1-2z\geqslant 0$, the
Gaussian curvature of a rotating Kerr horizon
increases monotonically from either pole towards
the equator. In particular, $\K=\min_{\mathcal H}K$.
Consequently, for any polar cap $\mathcal C$ with cap area $A(\mathcal C)$,
\begin{equation}
 \frac{1}{A(\mathcal C)}
 \int_{\mathcal C}K\,\dd A\geqslant\K,
\end{equation}
with equality approached as the cap shrinks to
a pole. Thus, if $\K\geqslant0$, Engman's criterion
is automatically satisfied for every polar cap.
Conversely, if $\K<0$, it is already violated by
every sufficiently small polar cap. Incidentally, when this occurs, the Gauss--Bonnet theorem implies that the equatorial annulus between the two regions of negative curvature carries more \emph{curvatura integra} than the entire Schwarzschild horizon.

To conclude, the limiting profile occurs at $z=1/4$, or $\chi=\sqrt{3}/2$, Smarr's threshold \cite{SmarrSurface,1804.04910}. The value is of course well-known, but the analysis above offers some new perspectives to understand how this value arises in detail. 

For later purposes, let us remark that 
beyond Smarr's threshold the two polar caps with $K<0$ occupy a fraction
\begin{equation}
 \frac{A_\text{caps}}{\AH}=1-\sqrt{\frac{1-z}{3z}}
 \qquad (z>1/4)\label{caps}
\end{equation}
of the horizon. Indeed, $K$ vanishes at $|x|=x_c=\cos\theta_c=\sqrt{(1-z)/(3z)}$. Since $\dd A=u\,\dd x\,\dd\phi$, each cap has area $2\pi u(1-x_c)$. Their combined area, divided by $4\pi u$, gives Eq.~\eqref{caps}.

\subsection{What happens in the space of states?}
Write the Bekenstein-Hawking entropy as $S=\sigma u$, where $\sigma\equiv \pi/G$. The first law $\dd M=T\,\dd S+\omega\,\dd J$ \cite{BCH} gives a convenient way to transform the Ruppeiner metric Eq.~\eqref{hess} to the coordinates $(u,\omega)$. With $\odot$ denoting the symmetrized tensor product, we have \cite{1507.06097}
\begin{equation}
 T g^{\rm R}=\dd T\odot\dd S+\dd\omega\odot\dd J.
 \label{first}
\end{equation}
Some care is required here. Although the Ruppeiner metric, once constructed, transforms as a tensor, its Hessian form is not in general preserved under nonlinear coordinate transformations
\cite{0802.1326,1507.06097}. Indeed, since $S=\sigma u$, taking the negative of the matrix of ordinary second derivatives of $S$
directly with respect to $(u,\omega)$ would yield the zero matrix.

To evaluate the metric in these coordinates, it is
convenient to perform a partial Legendre transformation (see also \cite{1905.01733}).

The partial Legendre transformation
\begin{equation}
 \psi\equiv M-\omega J=\frac{\sqrt{u(1-z)}}{2G},
 \qquad \dd\psi=T\,\dd S-J\,\dd\omega
 \label{leg}
\end{equation}
makes the mixed terms in Eq.~\eqref{first} cancel. Hence
\begin{align}
 \frac{g^{\rm R}}{\sigma}
 &=\frac{\psi_{uu}\,\dd u^2-\psi_{\omega\omega}\,\dd\omega^2}{\psi_u}
 \label{diagonal}\\
 &=\frac{-\dd u^2/(2u)+2u^2\dd\omega^2}{(1-z)(1-2z)}.\label{metric}
\end{align}
In particular, the metric is regular and Lorentzian at the embedding threshold $z=1/4$. Note that, in particular, the coordinate vector $(\partial/\partial u)_\omega$ tangent to a curve of fixed $\omega$ is timelike.

Setting $v=u^{-1/2}$ gives the conformally flat form of the Ruppeiner metric as
\begin{equation}
 g^{\rm R}=\frac{2\sigma(-\dd v^2+\dd\omega^2)}
 {(v^2-\omega^2)(v^2-2\omega^2)}.
\end{equation}
With the curvature convention specified in Sec.~\ref{intro}, the Ruppeiner scalar curvature of a Kerr black hole \cite{gr-qc/0304015,0802.1326} can be written as
\begin{equation}
 \R=-\frac{1}{\sigma}\left(\omega^2+\frac{1}{\Ds}\right),\label{scalar}
\end{equation}
where 
\begin{equation}
\Ds\equiv r_+^2-a^2=u(1-2u\omega^2).\label{disc}
\end{equation}
The advantage of this form is that the entire area dependence at fixed $\omega$ resides in a quadratic polynomial $\Ds$, whose partial derivative with respect to $u$ is precisely the dimensionless polar curvature:
\begin{equation}
 \left(\frac{\partial\Ds}{\partial u}\right)_{\omega}
 =1-4u\omega^2=u\K.\label{bridge}
\end{equation}
Consequently, in terms of the Ruppeiner scalar curvature and the Bekenstein-Hawking entropy, we have
\begin{equation}
 \displaystyle S^2\left(\frac{\partial\R}{\partial S}\right)_{\Om}
 =\frac{u\K}{(1-2z)^2}.\label{master}
\end{equation}
We emphasize that the left-hand side involves only thermodynamic quantities. 

Furthermore, Equations~\eqref{capGB} and \eqref{master} give this derivative a direct geometrical meaning. For a cap of area $A(\mathcal C)$ shrinking to the north pole,
\begin{equation*}
 \lim_{\ell\to0}\frac{2\pi-(\dd C/\dd\ell)}{A(\mathcal C)}
 =\K=\frac{(1-2z)^2}{u}\,
 S^2\left(\frac{\partial\R}{\partial S}\right)_{\Om}.
\end{equation*}
For Kerr black holes, the sign of this limit decides Engman's condition for caps of \emph{all} sizes.

For $\omega\ne0$, $\Ds$ vanishes at both ends of the allowed area interval and has a unique maximum in between\footnote{If one works in the opposite sign convention for $\R$, maxima and minima are interchanged.}. The corresponding maximum of $\R$ is found to be
\begin{equation}
 S_*=\frac{\pi}{4G\omega^2},\qquad
 {\R}_*=-\frac{9G\omega^2}{\pi}.\label{peak}
\end{equation}
Thus, we have the remarkable inequality
\begin{equation}
|\R|\geqslant \frac{9G\omega^2}{\pi}.\label{bound}
\end{equation}
In other words, among all Kerr black holes with the same nonzero angular velocity, the one whose horizon is marginally embeddable has the smallest absolute Ruppeiner curvature. \emph{The Ruppeiner geometry knows about embeddability\footnote{Incidentally, the embedding criterion also admits a spectral characterization. Engman and Cordero Soto
\cite{math-ph/0509067} showed that the intrinsic horizon metric can be reconstructed from two spectral traces
$\gamma_0$ and $\gamma_1$, defined as the sums of the reciprocals of the positive eigenvalues of the horizon
Laplacian in the azimuthal sectors $m=0$ and $m=1$, respectively. In our notation,
$\gamma_1=u$ and $\gamma_0=u(1-2z/3)$. Consequently, $u\K=6\gamma_0/\gamma_1-5$, so that
the horizon admits the Euclidean embedding precisely
when $\gamma_0/\gamma_1\geqslant 5/6$.}}.

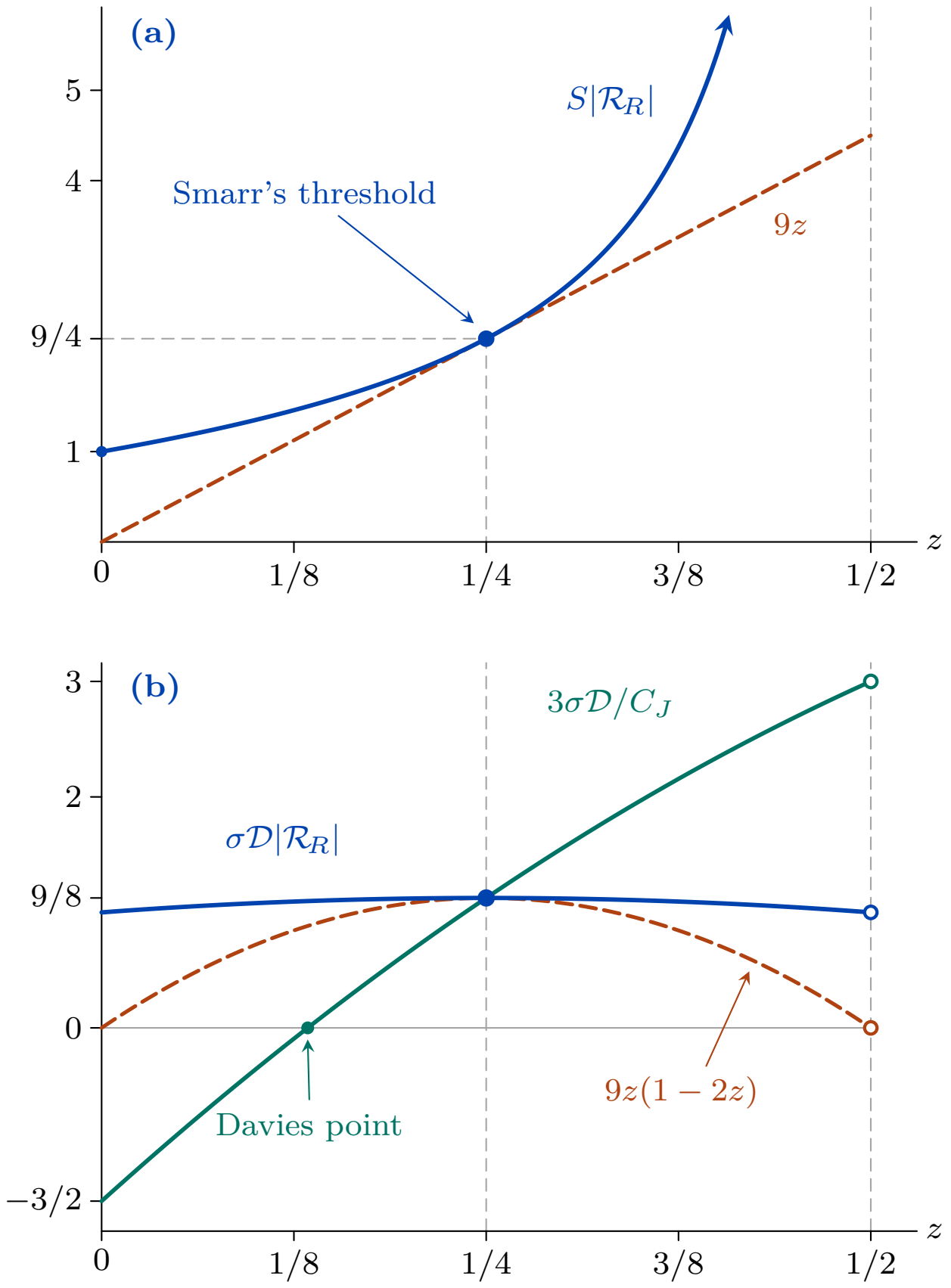
\begin{figure}[t]
\centering
\begingroup
\definecolor{BoundBlue}{RGB}{0,66,174}
\definecolor{BoundRed}{RGB}{175,66,16}
\definecolor{BoundGreen}{RGB}{0,116,100}
\begin{tikzpicture}[x=13.45cm,y=.79cm,font=\footnotesize,
 line join=round,line cap=round,inner sep=2pt]
 \node[BoundBlue,anchor=west] at (.012,5.62) {\textbf{(a)}};
 \draw[gray!70,densely dashed] (0,2.25)--(.25,2.25)--(.25,0);
 \draw[gray!70,densely dashed] (.5,0)--(.5,5.92);
 \draw (0,5.92)--(0,0)--(.53,0) node[right] {$z$};
 \foreach \p/\q in {0/0,.125/{1/8},.25/{1/4},.375/{3/8},.5/{1/2}}{
   \draw (\p,0)--++(0,-.115) node[below] {$\q$};}
 \foreach \p/\q in {1/1,2.25/{9/4},4/4,5/5}{
   \draw (0,\p)--++(-.007,0) node[left] {$\q$};}
 \draw[BoundRed,line width=.95pt,dash pattern=on 4pt off 2pt] (0,0)--(.5,4.5);
 \draw[BoundBlue,line width=1.1pt,->,>=stealth,domain=0:.41,samples=165]
   plot (\x,{\x+1/(1-2*\x)});
 \fill[BoundBlue] (0,1) circle (1.4pt);
 \node[BoundBlue] at (.331,4.88) {$S|\R|$};
 \node[BoundRed] at (.448,3.52) {$9z$};
 \fill[BoundBlue] (.25,2.25) circle (2.05pt);
 \node[BoundBlue] at (.132,3.87) {Smarr's threshold};
 \draw[BoundBlue,thin,->,>=stealth] (.154,3.61)--(.242,2.42);
 \begin{scope}[yshift=-4.25cm,y=1.01cm]
 \pgfmathsetmacro{\zd}{1-sqrt(3)/2}
 \node[BoundBlue,anchor=west] at (.012,2.94) {\textbf{(b)}};
 \draw[gray!70,densely dashed] (.25,-1.76)--(.25,3.16);
 \draw[gray!70,densely dashed] (.5,-1.76)--(.5,3.16);
 \draw[gray!70] (0,0)--(.5,0);
 \draw (0,3.16)--(0,-1.76)--(.53,-1.76) node[right] {$z$};
 \foreach \p/\q in {0/0,.125/{1/8},.25/{1/4},.375/{3/8},.5/{1/2}}{
   \draw (\p,-1.76)--++(0,-.08) node[below] {$\q$};}
 \foreach \p/\q in {-1.5/{-3/2},0/0,1.125/{9/8},2/2,3/3}{
   \draw (0,\p)--++(-.007,0) node[left] {$\q$};}
 \draw[BoundRed,line width=.95pt,dash pattern=on 4pt off 2pt,domain=0:.5,samples=165]
   plot (\x,{9*\x*(1-2*\x)});
 \draw[BoundBlue,line width=1.1pt,domain=0:.5,samples=165]
   plot (\x,{1+\x-2*\x*\x});
 \draw[BoundGreen,line width=1.05pt,domain=0:.5,samples=165]
   plot (\x,{1.5*(-1+8*\x-4*\x*\x)});
 \foreach \p/\c in {0/BoundRed,1/BoundBlue,3/BoundGreen}{
   \draw[\c,fill=white,line width=.8pt] (.5,\p) circle(1.55pt);}
 \fill[BoundGreen] (\zd,0) circle (1.6pt);
 \node[BoundGreen] at (.135,-.86) {Davies point};
 \draw[BoundGreen,thin,->,>=stealth] (.135,-.62)--(\zd,-.10);
 \fill[BoundBlue] (.25,1.125) circle (2.15pt);
 \node[BoundBlue] at (.118,1.63) {$\sigma\Ds|\R|$};
 \node[BoundGreen] at (.331,2.81) {$3\sigma\Ds/C_J$};
 \node[BoundRed] at (.377,-.56) {$9z(1-2z)$};
 \draw[BoundRed,thin,->,>=stealth] (.393,-.33)--(.421,.49);
 \end{scope}

\end{tikzpicture}
\endgroup
\caption{{(a) The sharp bound~\eqref{bound} multiplied by the entropy $S$. The curve $S|\R|$ and the dashed line $9z$ touch at $(1/4,9/4)$, where $\K=0$. The scaled curvature increases monotonically, whereas $|\R|$ itself is minimized there at fixed nonzero $\omega$. (b) Multiplication by $1-2z$ brings the extremal limits into view (open circles). The green curve $3\sigma\Ds/C_J$ passes through zero at the Davies point and crosses the blue curve at $(1/4,9/8)$. The horizon is embeddable wherever the blue curve lies on or above the green one.}}
\label{fig:bound}
\end{figure}

In fact, by Eq.~\eqref{scalar} the difference between the two sides of Eq.~\eqref{bound} is exactly $(u\K)^2/(\sigma\Ds)$. Multiplying by $S$ gives
\begin{equation}
 S|\R|-9z=\frac{(1-4z)^2}{1-2z}
           =\frac{(u\K)^2}{1-2z}.\label{gap}
\end{equation}
Thus the line of slope $9$ through the origin is tangent to the curve $S|\R|=z+1/(1-2z)$ precisely at Smarr's threshold (Fig.~\ref{fig:bound}).

On the nonrotating axis of the Kerr state space, Eq.~\eqref{scalar} gives $\R=-1/S$. The maximum recedes to infinite entropy as $\omega\to0$.\footnote{This is a limit of the curvature of a two-dimensional state space. The one-dimensional Schwarzschild family has identically vanishing intrinsic curvature. For the dependence on the choice of state space see Refs.~\cite{0706.3450,1910.12182}.} On the other hand, at fixed $\chi$ one has $\R=-[z+1/(1-2z)]/S$. Interestingly, the derivative along that direction is positive even for horizons with negative polar curvature.

Can we tell on which side of Smarr's threshold a given black hole lies without differentiating $\R$? Equation~\eqref{gap} has lost the sign of $\K$ since the RHS has been squared. It turns out that we can recover it with the help of the heat capacity at fixed angular momentum, $C_J\equiv T(\partial S/\partial T)_J$. Indeed, from
\begin{equation*}
 M^2=\frac{S}{4\pi G}+\frac{\pi J^2}{GS},\qquad
 \left(\frac{2\pi J}{S}\right)^2=\frac{z}{1-z},
\end{equation*}
and $T=(\partial M/\partial S)_J$, we obtain the ratio
\begin{equation}
 \frac{S}{C_J}=\frac{S}{T}\left(\frac{\partial T}{\partial S}\right)_J
 =\frac{-1+8z-4z^2}{2(1-2z)}.\label{CJ}
\end{equation}
The reciprocal heat capacity vanishes at the Davies point \cite{Davies}, $z_{\rm D}=1-\sqrt{3}/2$, well below Smarr's $z=1/4$.

Subtracting three times Eq.~\eqref{CJ} from $S|\R|$ gives
\begin{equation}
 S\left(|\R|-\frac{3}{C_J}\right)
 =\frac{5-2z}{2(1-2z)}\,u\K.\label{CJgap}
\end{equation}
The coefficient of $u\K$ is strictly positive throughout the nonextremal family. Thus the horizon admits a global isometric embedding in Euclidean three-space as a surface of revolution if and only if
\begin{equation}
 |\R|\geqslant\frac{3}{C_J}.\label{CJbound}
\end{equation}
This is automatic for $C_J<0$, and at the Davies point we understand $1/C_J$ by continuity. At Smarr's threshold $S|\R|=9/4$ and $C_J/S=4/3$, so that $|\R|C_J=3$. For comparison, $|\R|C_J\to1$ in the extremal limit \cite{0802.1326,2304.06187}.

The distinction between Eqs.~\eqref{bound} and~\eqref{CJbound} is particularly transparent if we multiply both by $\sigma\Ds=S(1-2z)$. By Eq.~\eqref{scalar},
\begin{equation}
 \sigma\Ds|\R|=1+z(1-2z)=\frac{9-(u\K)^2}{8}.
 \label{scaledR}
\end{equation}
Thus $1\leqslant\sigma\Ds|\R|\leqslant9/8$. The lower bound is attained for Schwarzschild and approached again in the extremal limit. At the maximum, the curve $9z(1-2z)$ touches the curvature curve, whereas $3\sigma\Ds/C_J$ crosses it (Fig.~\ref{fig:bound}). Indeed, the difference in Eq.~\eqref{gap} has a double zero at $z=1/4$, whereas the difference in Eq.~\eqref{CJgap} has a simple zero there.

\section{The Thermodynamics of the Embedding Threshold}\label{balance}

There is a curious way of arriving at $\chi=\sqrt{3}/2$ without ever looking at the horizon metric. 
First, let us introduce the inverse-radius scale \cite{2407.21114}
\begin{equation}
 \IRS=\frac{1}{4\pi r_+}.\label{irs}
\end{equation}
Here $r_+$ is the Boyer--Lindquist radius in Eq.~\eqref{area}, not the area radius $\sqrt u$. Equation~\eqref{irs} assigns the temperature of a Schwarzschild black hole with horizon radius $r_+$ to the rotating black hole. For the Schwarzschild case it of course reduces to the correct Hawking temperature, but otherwise there will be an estimation error. 

In my joint work with Good \cite{2407.21114}, we found, interestingly, that $\IRS + T = 2T_{\rm Sch}$, where $T_{\rm Sch}$ denotes the temperature of a Schwarzschild black hole of the same mass.
In addition, we observed that the relative error 
\begin{equation}
\epsilon\equiv \frac{\IRS-T}{T}
\end{equation}
\emph{reaches unity precisely at the embedding threshold}. One obvious question that remained unanswered in \cite{2407.21114} is this: why should the success of such a simple estimate have anything to do with the shape of the horizon? In this section we will provide an interpretation of this error ratio in terms of the thermodynamic quantities in Kerr spacetime.

\subsection{The Spring Constant and the Inverse-Radius Temperature Estimate}
Recall the effective spring constant $k$ of the Kerr black hole \cite{1412.5432,2108.13435}. In terms of the surface gravity $\kappa_0$ of a Schwarzschild black hole of the same \emph{mass}, one has
\begin{equation}
 2\pi T=\kappa_0-k,\qquad
 \kappa_0=\frac{1}{4GM},\qquad k=GM\omega^2.
\end{equation}
The name comes from the harmonic oscillator relation $k=m\omega^2$, with the horizon angular velocity playing the role of the oscillator frequency.

\begin{figure}[t]
\centering
\begingroup
\definecolor{SpringBlue}{RGB}{0,100,119}
\definecolor{SpringRed}{RGB}{175,66,16}
\definecolor{SpringViolet}{RGB}{85,63,143}
\definecolor{SpringGray}{RGB}{110,118,125}
\begin{tikzpicture}[x=13.5cm,y=2.95cm,font=\footnotesize,
  line join=round,line cap=round,inner sep=2pt,
  guide/.style={SpringGray,densely dashed,line width=.42pt},
  faint/.style={SpringGray!65,line width=.35pt,densely dotted},
  curve/.style={line width=1.03pt}]
  \draw[guide] (.25,0)--(.25,1.33);
  \draw[guide] (.5,0)--(.5,1.33);
  \node[above] at (.25,1.35) {Smarr's threshold};
  \node[above] at (.5,1.35) {Extremality};
  \draw[faint] (0,1)--(.5,1);
  \draw[faint] (0,1/3)--(.25,1/3);
  \draw[faint] (0,1/8)--(.25,1/8);
  \draw (0,1.33)--(0,0)--(.53,0) node[right] {$z$};
  \foreach \zval/\ztxt in {0/0,.125/{1/8},.25/{1/4},.375/{3/8},.5/{1/2}}{
    \draw (\zval,0)--++(0,-.035) node[below] {$\ztxt$};}
  \foreach \v/\vt in {.125/{1/8},.333333/{1/3},1/1}{
    \draw (0,\v)--++(-.008,0) node[left] {$\vt$};}
  \draw[SpringRed,curve,->,>=stealth,domain=0:0.285714,samples=90]
    plot (\x,{2*\x/(1-2*\x)});
  \draw[SpringBlue,curve,domain=0:.5,samples=90]
    plot (\x,{\x/(1-\x)});
  \draw[SpringViolet,curve] (0,0)--(.5,.25);
  \node[SpringRed] at (.147,.55) {$\epsilon$};
  \node[SpringRed] at (.392,1.195) {$\epsilon\to\infty$ as $z\to 1/2$};
  \node[SpringBlue] at (.351,.65) {$k_*$};
  \node[SpringViolet] at (.363,.274) {$kr_+$};
  \foreach \xv/\yv/\col in {.25/1/SpringRed,.25/.333333/SpringBlue,
        .25/.125/SpringViolet,.5/1/SpringBlue,.5/.25/SpringViolet}{
    \fill[\col] (\xv,\yv) circle (1.72pt);}
  \node[SpringBlue,right] at (.508,1) {$1$};
  \node[SpringViolet,right] at (.508,.25) {$1/4$};
\end{tikzpicture}
\endgroup
\caption{At Smarr's threshold, the relative error
$\epsilon$ reaches unity, whereas $k_*$ and the
``Hookean force'' $kr_+$ have reached only one
third and one half of their respective extremal
values. The arrow indicates continuation beyond
the plotted range.}
\label{fig:spring}
\end{figure}
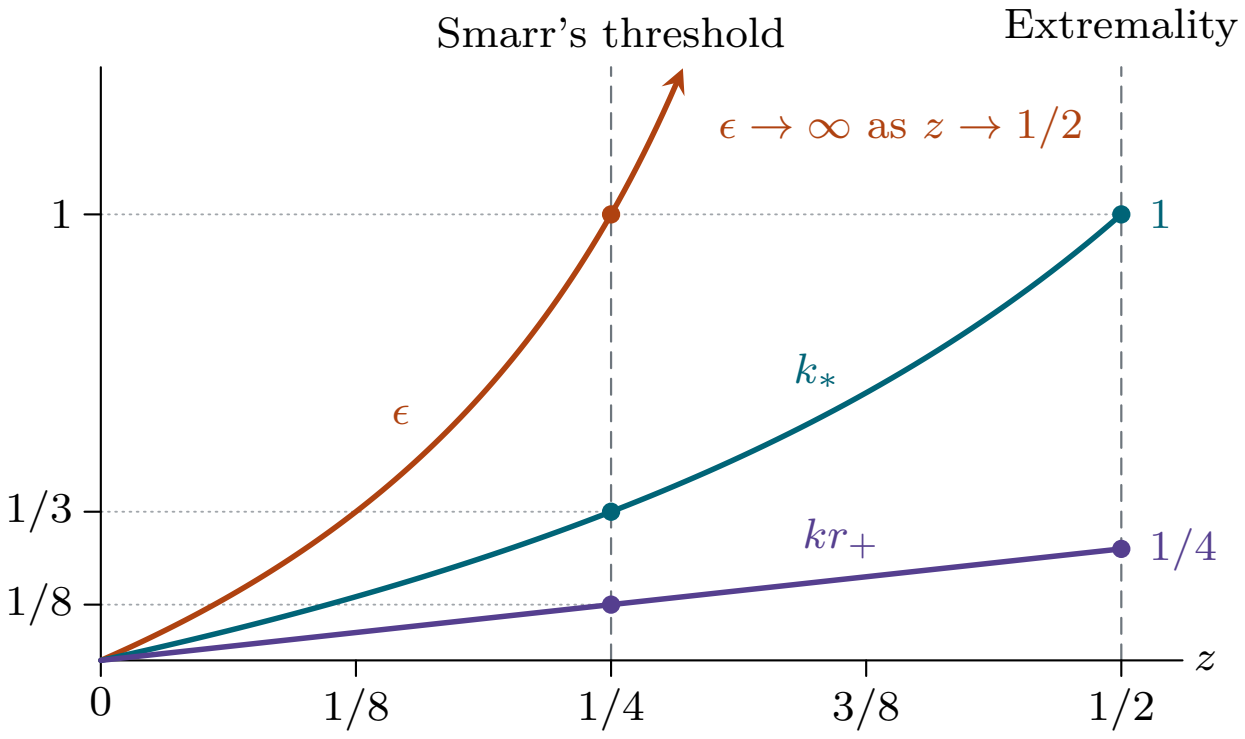

Following \cite{1412.5432}, let us define the dimensionless spring constant $k_*\equiv k/\kappa_0$. Eqs.~\eqref{area} and \eqref{spin} then give
\begin{equation}
 k_*=\frac{a^2}{r_+^2}=\frac{z}{1-z},\qquad
 kr_+=\frac{z}{2},\qquad 4\pi r_+T=1-2z.
\end{equation}
Thus the dimensionless analogous ``Hookean force'' $kr_+$ reaches $1/8$, half its extremal value \cite{1412.5432}, when the embedding threshold is reached. At this point the decrease in surface gravity relative to Schwarzschild at fixed mass is only one third. Yet the relative error of the inverse-radius estimate is
\begin{equation}
 \ep=\frac{\IRS-T}{T}=\frac{2z}{1-2z}
     =\frac{2k_*}{1-k_*},\label{err}
\end{equation}
which equals unity at $k_*=1/3$. See Fig.~\ref{fig:spring}.

\subsection{The Smarr Formula and the Polar Curvature}
The Smarr formula for Kerr \cite{SmarrMass} gives
\begin{equation}
 M=2TS+2\omega J,\qquad
 \omega J=Mz,\quad TS=\frac{M}{2}(1-2z).
 \label{smarr}
\end{equation}
Multiplying Eq.~\eqref{irs} by the actual entropy of the rotating black hole gives
\begin{equation}
 \IRS S=\frac{u}{4Gr_+}=\frac M2=TS+\omega J.
\end{equation}
The inverse-radius estimate therefore assigns the \emph{entire} mass to an effective thermal term governed by $\IRS$. It follows that
\begin{equation}
 \ep=\frac{\omega J}{TS},\qquad
 u\K=\frac{TS-\omega J}{TS+\omega J}=\frac{1-\ep}{1+\ep}.
 \label{imbalance}
\end{equation}
In particular, the polar curvature in units of $1/u$ measures the fractional imbalance of the two terms in the mass formula. \emph{The error becomes unity when each supplies half the mass}, $TS=\omega J=M/4$. At that point the polar curvature has to vanish, and embeddability is lost only when $\omega J>TS$.

Equation~\eqref{master} now takes a particularly simple form,
\begin{equation}
\displaystyle S^2\left(\frac{\partial\R}{\partial S}\right)_{\Om}
 =1-\ep^2.\label{errorlaw}
\end{equation}
For slow rotation the temperature estimate already incurs an error of order $\chi^2$, whereas the dimensionless derivative first departs from its Schwarzschild value at order $\chi^4$.

Note also that since $\ep\geqslant 0$, the relative error of the inverse-radius estimate can be inferred directly from the variation of the Ruppeiner scalar at fixed horizon angular velocity. Recall that from Eq.~\eqref{err}, $\epsilon=2z/(1-2z)$. 
Thus $z={\epsilon}/[2(1+\epsilon)].$
Substituting this into Eq.~\eqref{caps} then gives, for $\ep>1$,
\begin{equation}
 \frac{A_\text{caps}}{\AH}=1-\sqrt{\frac{\ep+2}{3\ep}}.
 \label{areaerror}
\end{equation}
Thermodynamic geometry can thus tell us precisely how badly a purely geometrical estimate of the Hawking temperature fails.

The local-to-global character of this relation is worth emphasizing. Once the normalization of the horizon-generating Killing vector field is fixed, the Hawking temperature can be calculated from the first derivative of the horizon function evaluated at $r=r_+$. By contrast, determining $A_{\text{caps}}/\AH$ requires knowledge of the distribution of Gaussian curvature over the horizon. Remarkably, the relative error of the inverse-radius estimate of the former determines the latter exactly.

\subsection{Reciprocal Errors and a Symmetry of the Ruppeiner Curvature}
For fixed $\omega\ne0$ let $S_{\rm ext}=\sigma/(2\omega^2)$ denote the entropy of the extremal Kerr black hole. From Eq.~\eqref{smarr} we obtain
\begin{equation}
 s\equiv \frac{S}{S_{\rm ext}}=2z=\frac{2\omega J}{M},
 \qquad 1-s=\frac{2TS}{M}.
\end{equation}
It can be checked that $\Ds=s(1-s)/(2\omega^2)$, and so Eq.~\eqref{scalar} becomes
\begin{equation}
 \frac{\sigma\R}{\omega^2}=-1-\frac{2}{s(1-s)}
 =-5-2\left(\ep+\frac{1}{\ep}\right).\label{pair}
\end{equation}
Notice that each positive value of $\Ds$ below its maximum gives exactly two states related by
\begin{equation}
 s\longleftrightarrow1-s,\quad
 \ep\longleftrightarrow\ep^{-1},\quad
 u\K\longleftrightarrow -u\K,
 \label{swap}
\end{equation}
which leaves ${\sigma\R}/{\omega^2}$ invariant.
The two states have different masses and areas. It is the dimensionless polar curvatures that have equal magnitudes.

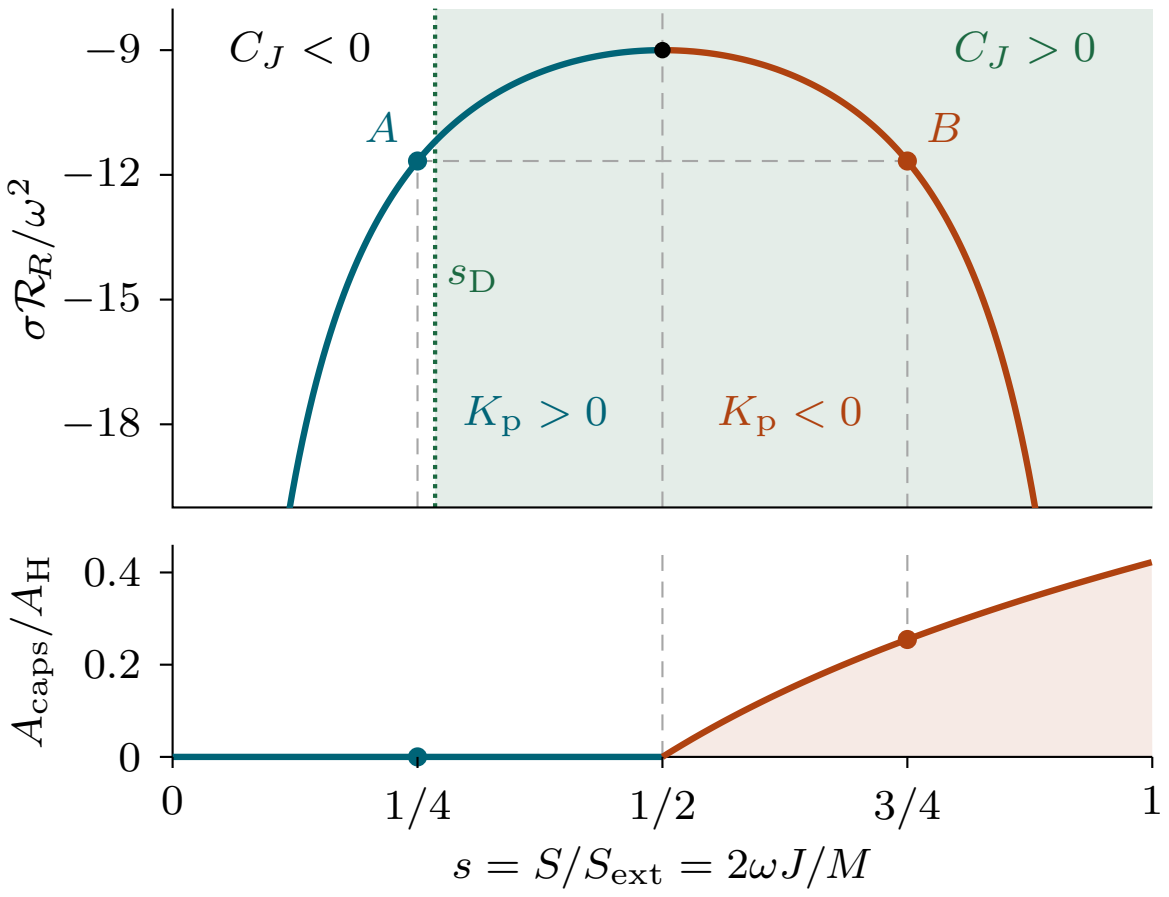
\begin{figure}[t]
\centering
\definecolor{sea}{RGB}{0,100,119}
\definecolor{russet}{RGB}{175,66,16}
\begin{tikzpicture}[x=6.48cm,y=.275cm,font=\footnotesize]

 \definecolor{CJgreen}{RGB}{27,105,65}
 \pgfmathsetmacro{\sDavies}{2-sqrt(3)}

 \fill[CJgreen!12] (\sDavies,-20) rectangle (1,-8);
 \draw[CJgreen,densely dotted,thick]
   (\sDavies,-20)--(\sDavies,-8);

 \node at (.13,-9) {$C_J<0$};
 \node[CJgreen] at (.87,-9) {$C_J>0$};
 \node[CJgreen,anchor=west,inner sep=2pt]
   at (\sDavies,-14.5) {$s_{\rm D}$};

 \draw[gray!70,densely dashed] (.5,-20)--(.5,-8);
 \draw[gray!70,densely dashed]
   (.25,-20)--(.25,-11.6667)--(.75,-11.6667)--(.75,-20);

 \draw (0,-8)--(0,-20)--(1,-20);
 \foreach \i in {-9,-12,-15,-18} {
   \draw (0,\i)--(-.013,\i) node[left]{\(\i\)};}
 \node[rotate=90] at (-.144,-14)
   {\(\sigma\R/\omega^2\)};

 \begin{scope}
 \clip (0,-20) rectangle (1,-8);
 \draw[sea,very thick,domain=.115:.5,samples=110]
   plot (\x,{-1-2/(\x*(1-\x))});
 \draw[russet,very thick,domain=.5:.885,samples=110]
   plot (\x,{-1-2/(\x*(1-\x))});
 \end{scope}

 \fill[sea] (.25,-11.6667) circle (1.8pt)
   node[above left] {$A$};
 \fill[russet] (.75,-11.6667) circle (1.8pt)
   node[above right] {$B$};
 \fill (.5,-9) circle (1.55pt);

 \node[sea] at (.37,-17.8){$\K>0$};
 \node[russet] at (.63,-17.8){$\K<0$};
 \begin{scope}[shift={(0,-26)},y=3.05cm]
  \draw[gray!70,densely dashed] (.5,0)--(.5,.46);
  \draw[gray!70,densely dashed] (.75,0)--(.75,.46);
  \fill[russet!11] (.5,0) -- plot[domain=.5:1,samples=50] (\x,{1-sqrt((2-\x)/(3*\x))}) -- (1,0) -- cycle;
  \draw (0,.46)--(0,0)--(1,0);
  \draw[sea,very thick] (0,0)--(.5,0);
  \draw[russet,very thick,domain=.5:1,samples=50] plot (\x,{1-sqrt((2-\x)/(3*\x))});
  \fill[sea] (.25,0) circle (1.8pt);
  \fill[russet] (.75,.254644) circle (1.8pt);
  \foreach \i in {0,0.2,0.4} {\draw (0,\i)--(-.013,\i) node[left]{\(\i\)};}
  \node[rotate=90] at (-.144,.23) {\(A_{\text{caps}}/\AH\)};
  \foreach \i/\j in {0/0,.25/{1/4},.5/{1/2},.75/{3/4},1/1}
   {\draw (\i,0)--(\i,-.024) node[below] {$\j$};}
  \node at (.5,-.24) {$s=S/S_{\rm ext}=2\omega J/M$};
 \end{scope}
\end{tikzpicture}
\caption{
These plots show the normalized Ruppeiner scalar curvature ($\sigma\mathcal{R}_R/\omega^2$, top) and the fraction of the horizon with negative Gaussian curvature ($A_{\text{caps}}/\AH$, bottom), as functions of $s=S/S_{\rm ext}$. Here the angular velocity $\omega$ is fixed, and $\sigma = \pi/G$. Smarr's embedding threshold occurs at $z=1/4$ and so at $s=1/2$, at which point the Ruppeiner scalar curvature attains its maximum. For all values of the curvature scalar below the maximum, there are two black holes that share the same Ruppeiner curvature scalar, but have different signs of the polar curvature, so only one of their horizons admits the Euclidean embedding. 
At points $A$ and $B$, the temperature errors are $1/3$ and $3$, respectively. The fraction of the horizon with negative Gaussian curvature (bottom) is zero at $A$ and $1-\sqrt{5}/3\simeq25.5\%$ at $B$. The maximum of $\R$ occurs just as the two polar caps of negative curvature begin to form. The endpoint $s=1$ denotes the extremal limit. The green shaded region in the upper panel
corresponds to $C_J>0$, with the dotted vertical
line marking the Davies point $s_{\rm D}=2-\sqrt{3}\simeq 0.268$, at which $C_J$ diverges.}\label{fig:pair}
\end{figure}

One can see the origin of this pairing directly in the angular velocity. At fixed $\Ds>0$, we have
\begin{equation}
 \omega=\frac{a}{\Ds+2a^2},\qquad
 \left(\frac{\partial\omega}{\partial a}\right)_{\Ds}
 =\frac{\Ds-2a^2}{(\Ds+2a^2)^2}=\K.
\end{equation}

For definiteness, consider positive spin. At fixed $\Ds>0$, the angular velocity increases with $a$ until $a=\sqrt{\Ds/2}$, where it attains its maximum, and decreases thereafter. Thus, for any $0<\omega<\omega_{\rm max}$, there are two distinct
values of $a$ satisfying
\begin{equation}
 2\omega a^2-a+\omega\Ds=0.
\end{equation}
Denoting these by $a_1$ and $a_2$, with $a_1<a_2$,
Vieta's formula gives the product
\begin{equation}
 a_1a_2=\frac{\Ds}{2}.
\end{equation}
Since $\ep=2a^2/\Ds$, it follows immediately that $\ep_1\ep_2=1$. The two black holes therefore have
\emph{reciprocal relative errors}. Moreover, their polar Gaussian curvatures have opposite signs, since they
lie on opposite sides of the maximum of $\omega(a)$. The two solutions merge precisely at the embedding
threshold, where $a=\sqrt{\Ds/2}$, $\K=0$ and $\ep=1$.

Given the above discussions, even with the angular velocity specified, a measurement of $\R$ alone generally cannot decide the embedding question. Indeed, observe that the two states in Fig.~\ref{fig:pair} have identical $\R$. One horizon has negative curvature over more than a quarter of its area while the other has none. Thermodynamics distinguishes them through the response of $\R$ to a change of entropy at fixed angular velocity. 

Alternatively, we could measure the heat capacity $C_J$. For the pair in Fig.~\ref{fig:pair}, Eq.~\eqref{CJ} gives $C_J/S=-24$ at $A$ and $8/23$ at $B$. In this particular example even the sign of $C_J$ suffices to distinguish the two. For a pair sufficiently close to Smarr's threshold, however, \emph{both} heat capacities are positive.
Indeed, this happens precisely when $2-\sqrt{3}<s<\sqrt{3}-1$, since the two black holes are related by $s\longleftrightarrow 1-s$.

The inversion symmetry $\ep\longleftrightarrow\ep^{-1}$ also suggests a connection with the Kasner ratio introduced in Ref.~\cite{2409.08236}.
Let us extend the Kasner ratio to a continuous function\footnote{It was originally defined for natural numbers. In particular $\mathcal K(3)=\sqrt{3}/2=|a|/(GM)$ is the Smarr's threshold.}:
\begin{equation}
 \mathcal K(x):=\frac{2\sqrt{x}}{1+x}
 =\mathcal K(1/x),\qquad x>0.
\end{equation}
The dimensionless Kerr spin satisfies $\chi=\mathcal K(k_*)$. Interestingly, the same
function appears here with the relative error as its argument. Indeed, Eq.~\eqref{pair} becomes
\begin{equation}
 \frac{\sigma\R}{\omega^2}
 =-1-\frac{8}{\mathcal K(\ep)^2},
\end{equation}
while Eq.~\eqref{imbalance} yields a unit circle 
\begin{equation}
 \mathcal K(\ep)^2+(u\K)^2=1.
\end{equation}
This identity admits an interesting geometrical interpretation. The Kasner ratio $\mathcal K(\ep)$ arises here from thermodynamic considerations,
whereas $u\K$ characterizes the intrinsic geometry of the horizon. Yet these two quantities together define a point on the unit circle. We thus encounter
once again a remarkable connection between the geometry of the thermodynamic state space and that of the event horizon.

In particular, Eq.~\eqref{scaledR} now reads
\begin{equation}
 \sigma\Ds|\R|=1+\frac{\mathcal K(\ep)^2}{8}.
 \label{scaledKasner}
\end{equation}
The upper bound $9/8$ is attained when the relative error is exactly $100\%$. For $\ep>0$, replacing $\ep$ by its reciprocal leaves $\sigma\Ds|\R|$ unchanged but reverses the sign of $u\K$, and hence that of $|\R|-3/C_J$.

For positive spin at fixed $\Ds$, we also have $\omega/\omega_{\rm max}=\mathcal K(\ep)$.
Whereas the inversion of $k_*$ generally takes us outside its physical range, the inversion of $\ep$
relates two physical Kerr black holes. Its unique fixed point $\ep=1$ corresponds precisely to the embedding threshold.

\section{Why Euclidean Space?}\label{ambient}

One obvious question should be addressed. We have shown that the Ruppeiner scalar curvature contains information about whether the Kerr horizon can be isometrically embedded in $\mathbb{R}^3$ as a surface of revolution. Of course, one can choose other ambient spaces. The choice of ambient space is, after all, extrinsic to the horizon. This auxiliary space never enters the first law of black hole thermodynamics either. 
So why should thermodynamic geometry care about Euclidean three-space? Such a preference for Euclidean geometry would have an almost Kantian flavour.

It turns out that Ruppeiner geometry does \emph{not} directly care about $\mathbb{R}^3$. 
Equation~\eqref{master} determines an \emph{intrinsic} quantity, i.e. the \emph{minimum Gaussian curvature} of the Kerr horizon. The choice of ambient space actually tells us what to compare it with.
Euclidean space appears privileged only because its curvature vanishes.

At a pole of a $C^2$ surface of revolution, symmetry forces the two principal curvatures to coincide. Denote their common value by $\lambda$. In a space of constant sectional curvature $\bar K$, the Gauss equation gives
\begin{equation}
 \K=\bar K+\lambda^2\geqslant\bar K.\label{ambientGauss}
\end{equation}
Euclidean space introduces no curvature scale. For $\bar K=0$, the embedding condition at the pole is thus simply $\K \geqslant 0$. Therefore by Eq.~\eqref{master}, the 
\emph{sign} of the derivative $\left({\partial\R}/{\partial S}\right)_{\Om}$ suffices to determine the embeddability of a given Kerr geometry.

If $\K<0$, how much negative ambient curvature is needed? Gibbons, Herdeiro and Rebelo \cite{0906.2768} had already constructed global embeddings in hyperbolic 3-space $\mathbb H^3_L$, where $\bar K=-1/L^2$. Dunajski and Tod \cite{2107.12400} subsequently used the largest admissible $L$ to calculate the quasi-local mass of the Kerr horizon.

The Gauss equation, however, only provides a necessary condition for the existence of such an embedding. Even if there is no obstruction at the poles, what guarantees that we shall not encounter one elsewhere
on the horizon, thereby imposing a more stringent upper bound on $L$? We shall now show that, for the Kerr geometry, the polar bound is in fact sharp.

Whereas Refs.~\cite{0906.2768,2107.12400} employ the upper half-space model of hyperbolic space, it is particularly convenient for our purpose to adopt cylindrical coordinates
(see also \cite{1406.7659}). Writing $F=1+\rho^2/L^2$, the hyperbolic metric takes the form
\begin{equation}
 \dd s^2=F^{-1}\dd\rho^2+\rho^2\dd\phi^2+F\,\dd H^2.
\end{equation}
Here $H$ measures distance along the axis. Writing dots for $\dd/\dd\ell$, the unit speed condition on the meridian\footnote{Namely, \begin{equation}
1=\frac{\dot\rho^2}{F}+F\dot H^2.
\end{equation}
} and the identity $\ddot\rho=-K\rho$ give
\begin{align}
 F^2\dot H^2&{}=F-\dot\rho^2,\label{hypProfile}\\
 \frac{\dd}{\dd\ell}(F-\dot\rho^2)
 &{}=2\rho\dot\rho\left(K+\frac{1}{L^2}\right).\label{hypTest}
\end{align}

At either pole, $F-\dot\rho^2=0$. If
$\K<-1/L^2$, this quantity becomes negative
sufficiently close to the pole, precluding the
embedding. Conversely, suppose that
$\K\geqslant-1/L^2$. Since $\K$ is the minimum
Gaussian curvature of the horizon, we have
\begin{equation}
 K+\frac{1}{L^2}\geqslant
 \K+\frac{1}{L^2}\geqslant 0.
\end{equation}
Thus $F-\dot\rho^2$ increases monotonically as we move from either pole towards the equator.
Choosing the same sign of $\dot H$ on both hemispheres gives a monotone height and hence a global embedding as a surface of revolution.\footnote{At saturation, $\K=-1/L^2$, the expansion of $F-\dot\rho^2$ in powers of $\rho^2/u$ at either pole starts with $3z(1-2z)\rho^4/u^2$. Thus $\dd H/\dd\rho$ vanishes quadratically, and the height relative to the pole starts with a cubic term in $\rho$. The limiting surface is therefore $C^2$ at the poles. This also holds at Smarr's threshold in Euclidean space.}
This argument is indeed very similar to the one in Sec.~\ref{geometry} used to show that a pointwise test at the poles suffices for the Kerr geometry.

For $\ep>1$, we have $\K<0$, so that the
necessary and sufficient condition
$\K\geqslant-1/L^2$ can be rewritten as
\begin{equation}
 L\leqslant L_{\max}:=(-\K)^{-1/2}.
\end{equation}
In other words, $L_{\max}$ tells us how close
the ambient space can be to being flat while
still admitting an isometric embedding of the
horizon as a surface of revolution. 

By Eqs.~\eqref{master} and \eqref{imbalance}, we also have 
\begin{equation}
\begin{aligned}
 \frac{u}{L_{\max}^2}
 &=-(1-2z)^2 S^2\left(\frac{\partial\R}{\partial S}\right)_{\Om}\\
 &=\frac{\omega J-TS}{\omega J+TS}
 =\frac{\ep-1}{\ep+1}.
 \end{aligned}\label{hyperbolic}
\end{equation}
The relative error of the inverse-radius temperature estimate thus fixes $L_{\max}/\sqrt u$. This ratio diverges as $\ep\to1^+$, recovering the Euclidean limit, and tends to unity at extremality.

Also, recalling that $u=\AH/(4\pi)$, Eq.~\eqref{hyperbolic} yields\footnote{Incidentally, if we define $y=\sqrt{u}/L_{\max}$, the relative error can be expressed in terms of hyperbolic functions as
\begin{equation}
\epsilon=\frac{1+y^2}{1-y^2}
=\cosh(2\operatorname{arctanh}y).
\end{equation}
}
\begin{equation}
\epsilon = \frac{L_{\max}^2+u}{L_{\max}^2-u}={\frac{4\pi L_{\max}^2+\AH}{4\pi L_{\max}^2-\AH}}.
\end{equation}
The relative error in a Hawking temperature estimate can therefore be determined from two purely geometrical quantities, the horizon area and the largest admissible hyperbolic curvature radius. In this form the limiting cases become transparent. At Smarr's threshold $L_{\max}/\sqrt{u}\to\infty$ and $\epsilon\to 1^+$, while at extremality $L_{\max}/\sqrt{u}\to 1^+$ and $\epsilon\to\infty$.

For any black hole pair related by Eq.~\eqref{swap}, with $\ep_A<1<\ep_B$,
\begin{equation}
 \frac{u_B}{L_{\max,B}^2}=-u_B K_{{\rm p},B}
 =u_A K_{{\rm p},A}.\label{ambientpair}
\end{equation}
Thus the dimensionless polar curvature of one horizon even tells us how much negative ambient curvature its partner requires. For the black hole pair in Fig.~\ref{fig:pair}, $u_A K_{{\rm p},A}=1/2$, so $L_{\max,B}=\sqrt{2u_B}$.

\section{Discussion: Must We Know What a Black Hole Is Made Of?}\label{discussion}

Let us return to Smarr's question \cite{SmarrSurface}. Could the change in the geometry of the horizon signal an instability or a bifurcation? Curiously, it is in \emph{higher} dimensions that we find something akin to what Smarr had in mind. For singly spinning Myers--Perry black holes in six or more spacetime dimensions, {\AA}man and Pidokrajt \cite{hep-th/0510139} found that the Ruppeiner scalar diverges at the thermodynamic ultraspinning threshold. There is a subtlety here, however. The stationary perturbation at this threshold merely takes us to another member of the Myers--Perry family. The first axisymmetric mode that pinches the horizon appears at a higher spin \cite{0907.2248,1006.1904}.

In my work with Di Gennaro and Good \cite{2108.13435}, by extending the ``spring'' formulation of Kerr black holes \cite{1412.5432} to higher dimensions and employing Ruppeiner geometry, we examined a related
question raised by Emparan and Myers \cite{hep-th/0308056}: When, if at all, is it entropically favorable for a rapidly rotating black hole to split into two? Interestingly, although the Ruppeiner scalar of a singly spinning five-dimensional Myers--Perry black hole diverges only in the extremal limit \cite{hep-th/0510139}, fragmentation can already be entropically favorable before extremality is reached. Recall that singly spinning Myers--Perry black holes in six or more spacetime dimensions admit arbitrarily large angular momentum at fixed mass and hence have no extremal limit. In five dimensions, although an extremal limit exists, the ratio $|a|/r_+$ becomes arbitrarily large as extremality is approached.  In fact, in this limit the horizon area vanishes and one is left with a naked ring singularity \cite{hep-th/0308056,2108.13435}. In four dimensions, however, the extremal bound $|a|/r_+\leqslant 1$ prevents Kerr black holes from entering the regime in which the Emparan--Myers argument would favor fragmentation. 

It is thus rather satisfying that in the present work we find that even in four dimensions thermodynamic geometry can nevertheless detect Smarr's geometrical division. The Ruppeiner scalar remains perfectly regular across the threshold, but its derivative at fixed angular velocity changes sign. 

Ruppeiner geometry has been widely applied to study black hole thermodynamics in the literature, especially thermodynamic instability and phase transitions. The scalar curvature of the Ruppeiner metric, $\mathcal{R}_R$, plays a crucial role in these analyses. A widely used conjecture --- following evidence accumulated from \emph{non-black hole systems} --- is that in our sign convention $\R$ is negative for predominantly repulsive interactions and positive for predominantly attractive interactions. These are sometimes referred to as ``Fermi-like'' and ``Bose-like'', respectively, while $\R=0$ is associated with an ``ideal gas''-like behavior. In the comparison of ideal Fermi, classical and Bose gases, larger values of $\R$ correspond to larger fluctuations and hence to less stability in the sense of Refs.~\cite{J1,J2,2103.00935}. A divergence of $\R$ can signal a phase transition, though a phase transition can also occur without such a divergence. See \cite{2103.00935} and the discussion in \cite{brody}. 

There have been a few works in the literature that cast doubt on these conjectures. For example, in \cite{1407.5501}, the authors argued that the vanishing of the scalar curvature of Ruppeiner-like metrics does \emph{not} characterize the ideal gas. More recently, in \cite{2409.19264}, the authors showed that a hard-sphere gas, whose interaction is purely repulsive, nevertheless gives rise to zero Ruppeiner scalar curvature when the particle number is fixed. Furthermore, at fixed volume, they obtained a Ruppeiner scalar curvature of the ``wrong'' sign, which would suggest attraction. Clearly both interpretations are problematic for the same physical system. The authors then proposed a refinement of Ruppeiner's conjecture whereby, within the class of systems they considered, the ideal gas is characterized by the simultaneous vanishing of both curvature scalars. 

For black holes, Wei and Liu \cite{1502.00386} used mass and pressure as fluctuation variables for charged anti-de Sitter black holes. As Wei, Liu and Mann subsequently pointed out \cite{1906.10840}, the resulting Ruppeiner scalar curvature does not diverge at the critical point. This seems to conflict with the usual use of the curvature as a diagnostic of just such a point. With temperature and volume as fluctuation variables, however, they obtained a \emph{normalized} curvature that does diverge there \cite{1906.10840}. The distinction here is between different choices of fluctuating quantities and curvature normalization. A mere change of coordinates on a fixed state space cannot change the scalar curvature. Even within the interaction hypothesis, one might ask whether $\mathcal{R}_R = 0$ signifies zero interaction, or rather a balance between repulsive and attractive interactions. Similarly, even if $\R<0$ suggests an \emph{overall} Fermi-like behavior, how would one infer the relative numbers of fermionic and bosonic degrees of freedom from this sign?

The Davies point provides a particularly instructive example. Ruppeiner has recently suggested that critical slowing down might account for the clustering of the spins of black hole merger remnants near the Davies value $\chi\simeq0.681$ \cite{2601.04379}. The curvature that diverges in this proposal is obtained by allowing $M$ and $Q$ to fluctuate at fixed $J$ in the Kerr--Newman family and then evaluating the result at $Q=0$. Allowing the charge to fluctuate \emph{about} zero is of course quite different from requiring it to vanish identically. On our $(M,J)$ state space, Eq.~\eqref{scalar} is perfectly regular at the Davies point, even though $C_J$ diverges there. For a systematic treatment of how constraints on fluctuations enter the thermodynamic geometry of Kerr-AdS black holes, see Sahay \cite{1604.04181}, who also proposed interpreting $1/|\R|$ near criticality as a measure of the number of statistically independent domains.

On the other hand, Santoro and Preston \cite{math-ph/0505010} studied the curvature of the Weinhold metric for systems with two thermodynamic degrees of freedom, paying particular attention to what happens when the metric becomes degenerate and changes signature. It is worth emphasizing that nothing of the sort happens to the Ruppeiner metric at Smarr's threshold. What changes sign there is the \emph{polar Gaussian curvature} of the horizon.

We have mentioned in the Introduction that applying the Ruppeiner scalar curvature to black holes to classify the underlying interactions of their microstructures, whatever that means, is problematic because when the signature of the Ruppeiner metric is Lorentzian, the interpretation is not as straightforward\footnote{An attempt building on van der Waals-type models was made to supply an explanation for the interaction hypothesis using a characteristic interaction potential \cite{2108.07655}.}. The widespread use of analytic continuations between Lorentzian and Euclidean signatures in gravitational physics may have fostered a certain insensitivity to signature-dependent distinctions. In thermodynamic geometry, however, the continuation of a geometrical construction beyond its positive-definite domain does not automatically carry with it the statistical interpretation that motivated the construction in the first place. The Ruppeiner metric originates from Gaussian thermodynamic fluctuation theory. Positive definiteness is not merely a convenient geometric assumption; it is what makes the Gaussian fluctuation distribution normalizable in the first place. For a nondegenerate metric of indefinite signature, one can of course still compute a perfectly legitimate pseudo-Riemannian curvature, but its interpretation as a measure of microscopic interaction now requires an independent justification.

One can see the difficulty even without making the Gaussian approximation. For a regular classical Gibbs ensemble, the Fisher information matrix in the natural parameters is the covariance matrix of the corresponding observables \cite{JM1989,brody,0706.0559}. If the covariance matrix is nonsingular and the mean values are used as coordinates, the Fisher information metric is then represented by the
inverse covariance matrix. In the thermodynamic limit, when the ensembles are equivalent, one thus recovers the negative Hessian of the thermodynamic entropy. See also Lychagin's treatment of stable homogeneous mixtures \cite{Lychagin}, in which the Riemannian metric arises from the second central moments of measurements of extensive quantities. Quite generally, for a regular family of probability densities $p(x|\theta)$ and any tangent vector $v$, the Fisher information metric satisfies \cite{0706.0559,1808.08271}
\begin{equation}
 g^{\rm F}_{ij}v^iv^j
 =\left\langle\left(v^i\partial_i\log p\right)^2\right\rangle
 \geqslant 0.
\end{equation}
For Kerr, however, Eq.~\eqref{metric} gives
$g^{\rm R}_{uu}<0$. In other words, the coordinate
vector field $\partial_u$ is timelike with respect
to the Ruppeiner metric. Interestingly, it is precisely along the integral curves of $\partial_u$, i.e., at fixed $\omega$, that we varied the entropy to detect Smarr's threshold! Thus the Ruppeiner metric on the full $(M,J)$ state space cannot measure statistical distinguishability in the usual Fisher sense, irrespective of the choice of coordinates. (Restricting which quantities may fluctuate is a different question \cite{Rupp2007,0802.1326}).

What underscores the above discussion is the fact that the \emph{mathematical} extension of a construction need not entail the extension of its \emph{physical} interpretation. For example, the variance of a Bernoulli random variable is $p(1-p)$. As a polynomial, $p(1-p)$ is defined even for real $p$ outside the interval $[0,1]$. We would obtain a negative number, of course, but there is nothing mathematically illicit about a negative number. What we lose is the original interpretation as a variance. 

How much, then, does the mere fact that a metric is a Hessian tell us? Bryant \cite[Theorem~2]{2405.06998} has shown that \emph{every} smooth nondegenerate metric on a two-dimensional manifold, of either signature, can locally be written as the Hessian of some function in suitable coordinates. In higher dimensions a generic Riemannian metric does not have this property \cite{1312.1103}. In our case, however, both the function and the coordinates in Eq.~\eqref{hess} were specified in advance. In the language of Hessian geometry \cite{Shima,math/0401381}, $g^{\rm R}=-D\dd S$, where $D$ is the flat torsion-free connection for which $(M,J)$ are affine coordinates. This also explains why, although $S=\sigma u$ is linear in $u$, its covariant Hessian with respect to $D$ does not vanish in the coordinates $(u,\omega)$.
Indeed, in these coordinates,
\begin{equation}
 g^{\rm R}_{ij}=-\partial_i\partial_j S
 +\Gamma^k{}_{ij}(D)\,\partial_k S
 =\sigma\Gamma^u{}_{ij}(D).
\end{equation}
The ordinary second derivatives vanish, but the connection term survives. The connection coefficients of $D$ vanish in the affine coordinates $(M,J)$, but the transformation to $(u,\omega)$ is nonlinear. For example, Eq.~\eqref{metric} gives
\begin{equation}
 \Gamma^u{}_{uu}(D)=-\frac{1}{2u(1-z)(1-2z)}.
\end{equation}
Here $D$ is distinct from the Levi-Civita connection of the Ruppeiner metric.

Incidentally, Bryant's theorem applies equally well to the \emph{other} two-dimensional geometry we have been discussing. The intrinsic metric of the Kerr horizon can itself be written locally as a Hessian. Clearly, the corresponding potential cannot be identified with the Bekenstein–Hawking entropy, which is constant over any given stationary horizon\footnote{Interestingly, in the context of the AdS/CFT
correspondence, Matsueda and Suzuki \cite{1910.03190} constructed a Hessian potential that gives rise to the Ba\~nados--Teitelboim--Zanelli (BTZ) \emph{spacetime} metric and from which they also recovered the entanglement entropy formula for a $(1+1)$-dimensional conformal field theory at finite temperature. They further obtained,
via a Legendre transformation, a different Hessian potential that gives rise to the very same spacetime metric.}. 
Indeed, $\nabla\dd S_{\rm BH}=0$ for \emph{every} affine connection $\nabla$ on the horizon. Bryant's theorem guarantees the local existence of \emph{some} flat torsion-free connection $D_{\rm H}$ and a potential $\Phi$ such that $g_{\rm H}=D_{\rm H}\dd\Phi$. Thus, whatever $\Phi$ is, it cannot be the Bekenstein--Hawking entropy of that black hole. The existence of a Hessian representation alone therefore tells us very little about its physical interpretation.\footnote{There is a certain analogy here with the equivalence principle in general relativity. The existence of Riemann normal coordinates is a purely mathematical fact, which holds regardless of whether the metric describes gravitation. The physical content of the equivalence principle concerns, among other things, how matter behaves in such coordinates. Likewise, the existence of a Hessian representation of a metric says very little, by itself, about the physical significance of its potential.}

This is \emph{not} to say that an interaction interpretation is impossible for the Ruppeiner curvature of black holes, only that this no longer follows immediately from a fluctuation theory. But even if we accept that such an interaction interpretation exists, what we mean by ``interaction'' needs to be carefully clarified before the correspondence can be properly checked. Until then, the correspondence between Ruppeiner scalar curvature and interaction may be too vague to be useful beyond making statements like ``the Ruppeiner scalar of black hole $X$ in theory $Y$ in the regime $Z$ is negative and therefore its underlying microstructures are Fermi-like''. 

Physicists often proceed with a calculation before all the mathematical subtleties involved are fully understood. Historically, this has been a remarkably fruitful strategy (think of Feynman's path integral, for example\footnote{Perhaps an alternative title for the present
work would be ``How I Learned to Start Worrying and
Still Love Ruppeiner Geometry''. Cf.~Ref.~\cite{1201.2714}.}). In many instances, however, there is the benefit of experimental feedback to guide one's intuition. In the absence of such feedback, one runs the risk of building up a considerable body of literature upon a conjecture whose validity remains largely unexamined. After all, the repeated application of a conjecture to an ever-increasing number of systems does not, by itself, constitute independent evidence in its favour.

Of course, one hope was that by studying a zoo of different black hole solutions and comparing the signs of their Ruppeiner scalar curvature
with their known properties, one might glimpse some hints as to the behavior of the underlying microstructures. However,  
the hard-sphere gas example already shows that even when the microscopic constituents and their interaction potential are explicitly known, the sign of the thermodynamic curvature can be misleading. \emph{What, then, should we make of such an interpretation for black holes, whose microscopic constituents remain entirely unknown?} 

Perhaps a recently proposed mathematical framework that attempts to formulate a theory of Gaussian random variables with negative variance \cite{2504.02348} may prove useful to independently establish whatever statistical meaning the Ruppeiner geometry encodes. 

While we should probably not give up the hope of making sense of the interaction hypothesis just yet, a natural question we should ask is what good Ruppeiner geometry is beyond the interaction hypothesis. In this work, we claim that the Ruppeiner scalar curvature remains useful even if we do not know about the black hole microstructures. Just as ordinary thermodynamics was useful before statistical mechanics was formulated, thermodynamic geometry can yield interesting information on the geometry of the horizon, regardless of the general validity of the putative ``sign of interaction''. 

In fact, one can already do quite a bit with the metric itself. For example, Bravetti, Gruber and L\'opez-Monsalvo \cite{1511.06801} used the Weinhold metric to study how best to extract energy from a Kerr black hole in a finite time. Avramov \emph{et al.}~\cite{2410.11128} considered thermodynamic geodesics in the context of black hole evaporation and accretion. Here again the signature matters. Bravetti \emph{et al.}~\cite{1511.06801} restricted the admissible thermodynamic processes to spacelike curves with respect to the Weinhold metric, whereas Avramov \emph{et al.}~\cite{2410.11128} introduced an adjustable overall scale factor $\varepsilon$ in the thermodynamic metric to ensure a real thermodynamic length along the processes under consideration. An overall choice of sign, however, cannot render a Lorentzian metric positive
definite since $\det(\varepsilon g)=\varepsilon^2\det g<0$. Furthermore, the familiar Riemannian argument that sufficiently short geodesic segments minimize length does not in general carry over to spacelike geodesics in Lorentzian geometry.

What can the scalar curvature itself tell us about the spacetime geometry? Xu, Wu and Yang \cite{2002.00117} considered two thermodynamic descriptions of the charged BTZ black hole. In the extremal limit they found that the thermodynamic curvature diverges in the description in which the reverse isoperimetric inequality is saturated, but remains finite in the one in which it is violated. Xu \cite{2006.00665} subsequently investigated this proposed correspondence for an ultraspinning AdS black hole. Closer to our present example, Cai and Miao \cite{2107.08352} studied how the Ruppeiner scalar varies with the size and distortion of the shadow of Kerr and Kerr-AdS black holes at fixed angular momentum and pressure. However a black hole shadow still depends on the propagation of light outside the horizon. Our Equation~\eqref{master}, on the other hand, provides us access to the \emph{intrinsic} curvature of the horizon itself.

In particular, we have seen that the Ruppeiner geometry does know about the embeddability of the Kerr event horizon.
This answers Smarr's question in a thermodynamic sense. Smarr's threshold is a stationary point of $\R$ along a curve of fixed nonzero angular velocity. It requires no thermodynamic singularity and by itself implies neither a dynamical instability nor a bifurcation. 
The embedding threshold itself has of course been studied from many perspectives over the past few decades. However, as far as I know, the connection between this threshold and thermodynamic geometry has not been pointed out in the literature. Once the rotational term $2\omega J$ in the Smarr formula exceeds half the mass, a Euclidean surface of revolution can no longer accommodate the rate at which the circumference of a small circle grows away from either pole, and this information is tied to the properties of the Ruppeiner scalar curvature.

It is perhaps curious that while we detected Smarr's threshold by varying the entropy at fixed \emph{angular velocity}, we can also decide the embedding question by comparing $|\R|$ with a response at fixed \emph{angular momentum}, namely $3/C_J$. This is despite the fact that neither $C_J$ nor $\R$ changes sign at Smarr's threshold.

The connections between Ruppeiner geometry and the Kasner ratio introduced in \cite{2409.08236}, as well as the inverse-radius temperature scale introduced in \cite{2407.21114}, may be worth further investigation. It is reasonable to suspect that there are further mathematical surprises that await discovery. The asymptotically flat 4-dimensional Kerr geometry in general relativity apparently still has a lot to teach us. 

There are also intriguing examples in holography. For hyperbolic AdS black holes, Yerra and Bhamidipati \cite{2007.11515} found that the \emph{normalized} Ruppeiner curvature is constant along the zero-mass curve, which describes a renormalization group flow in the dual conformal field theory. Its value depends only on the dimension. In certain AdS examples with broken translational invariance, Babaei-Aghbolagh \emph{et al.}~\cite{2204.04927} related singularities of the thermodynamic curvature to zeros of the holographic complexity growth rate evaluated at the Lloyd bound.

Of course, going beyond general relativity,
one possible future direction is to investigate what happens if one
replaces the standard area law by a different entropy, as in Ref.~\cite{1702.05341}. In such a setting it would be interesting to identify an independently defined observable that the thermodynamic curvature predicts. Even in ordinary general relativity, the Kerr example suggests asking \emph{how the curvature varies, and what is held fixed}, before assigning physical significance to its sign. In view of possible implications for holography, perhaps one should start by examining what Ruppeiner geometry can reveal in Kerr-AdS spacetime.

\begingroup
\small
\setlength{\bibsep}{0.95pt}

\endgroup
\end{document}